\documentclass[pdflatex,sn-nature]{sn-jnl}

\usepackage{graphicx}%
\usepackage{multirow}%
\usepackage{amsmath,amssymb,amsfonts}%
\usepackage{amsthm}%
\usepackage{mathrsfs}%
\usepackage[title]{appendix}%
\usepackage{xcolor}%
\usepackage{textcomp}%
\usepackage{manyfoot}%
\usepackage{booktabs}%
\usepackage{algorithm}%
\usepackage{algorithmicx}%
\usepackage{algpseudocode}%
\usepackage{listings}%
\usepackage{subcaption}

\theoremstyle{thmstyleone}%
\theoremstyle{thmstyletwo}%
\theoremstyle{thmstylethree}%

\begin{document}

\title[PISN Feedback On Early SF]{Mechanical feedback from pair-instability supernovae reshapes early star formation}

\author*[1]{\fnm{Bocheng} \sur{Zhu}}\email{bczhu@zzu.edu.cn}

\author*[1,2]{\fnm{Liang} \sur{Gao}}\email{lgao@bao.ac.cn}

\affil*[1]{\orgdiv{Institute of Astrophysics, School of Physics}, \orgname{Zhengzhou University}, \orgaddress{\street{100 Science Avenue}, \city{Zhengzhou}, \postcode{450001}, \state{Henan}, \country{China}}}

\affil[2]{\orgdiv{Institute for Frontiers in Astronomy and Astrophysics}, \orgname{Beijing Normal University}, \orgaddress{\street{No.19 Xinjiekou Wai Street}, \city{Haidian District}, \postcode{102206}, \state{Beijing}, \country{China}}}


\abstract{Pair-instability supernovae (PISNe) from Population~III (Pop~III) stars of 140--260 solar masses produce the largest metal yields and release the most energy among all Pop~III supernovae, and are therefore widely expected to most efficiently seed Population~II (Pop~II) star formation. However, the cumulative impact of their extreme mechanical feedback on the early star formation budget remains unquantified. Here, using cosmological radiation-hydrodynamical simulations that vary the Pop~III initial mass function across four models with PISN fractions from 0\% to ${\sim}26\%$, we show that PISNe instead enhance Pop~III star formation while suppressing Pop~II formation. PISN blast waves compress pre-existing dense structures and trigger new Pop~III stars, establishing a positive feedback loop. A PISN fraction as low as ${\sim}3\%$ already shifts the stellar mass budget, and in the most extreme model Pop~III stellar mass increases by nearly an order of magnitude while Pop~II stellar mass decreases by a factor of ${\sim}6$. These trends are robust across three independent initial conditions, demonstrating that the Pop~III star formation rate is coupled to the IMF through PISN mechanical feedback not captured by current predictions of PISN event rates and high-redshift 21\,cm signals.
}

\maketitle

\section{Introduction}\label{sec:intro}

The first generation of stars, known as Population III (Pop III), formed from pristine, metal-free gas in the early Universe and played a central role in its subsequent evolution \citep{abel02,bromm02,bromm04,klessen23}. Through their supernova explosions, Pop III stars enriched the surrounding gas with the first heavy elements. Once the gas metallicity exceeded a critical threshold \citep{bromm01, schneider02, omukai05, schneider06}, it could cool efficiently and collapse to form metal-enriched Population II (Pop II) stars and the first galaxies \citep{by11}. This supernova-driven chemical enrichment is widely regarded as the primary mechanism driving the transition from Pop III to Pop II star formation \citep{wise12}.

Pair-instability supernovae (PISNe) represent the extreme case of this process. Pop III stars in the mass range of 140–260 solar masses are predicted to die as PISNe, thermonuclear explosions that completely unbind the star and release 10–100 times more kinetic energy than typical core-collapse supernovae (CCSNe) \citep{barkat67,hw02,heger03}. PISNe also produce the largest metal yields among all Pop III supernovae, ejecting tens of solar masses of metals per event. Given these large yields, PISNe are expected to accelerate the Pop III-to-Pop II transition most efficiently \citep{greif10,wise12}. However, whether the cumulative mechanical feedback from repeated PISN events can reshape the overall balance between Pop~III and Pop~II star formation has not been addressed.

Previous work has explored aspects of PISN mechanical feedback through simulations of individual events or their chemical enrichment aftermath \citep{greif07,greif10,chen17, latif20,magg22}, while semi-analytic models have modelled Pop~III star formation through radiation backgrounds and chemical enrichment \citep{trenti09,mebane18,visbal20,ventura24}. However, these simulations modelled individual events without varying the PISN fraction, and prescriptions do not capture the triggering of new star formation in neighbouring halos by PISN blast waves. No cosmological hydrodynamic simulation has systematically varied the PISN fraction of the Pop III IMF to quantify its cumulative impact on the star formation budget.

Here we address this question using cosmological radiation-hydrodynamical simulations\citep{zhu26} with \textsc{AREPO} \citep{springel10} in a $1\,c{\rm Mpc}/h$ box, systematically varying the Pop~III IMF across four models with PISN fractions from 0\% to $\sim$26\%. We find that, contrary to the expectation from their large metal yields, PISNe delay rather than accelerate the Pop~III-to-Pop~II transition, because their blast waves compress neighbouring pristine gas and trigger new Pop~III star formation faster than their metals can accumulate to form Pop~II stars. This effect may increase the Pop~III star formation rate density beyond current estimates for IMFs with non-negligible PISN fractions, with implications for expected PISN event rates and high-redshift 21\,cm signals.

\section{Results}\label{sec:result}

\begin{figure}
\centering
\includegraphics[width=\textwidth]{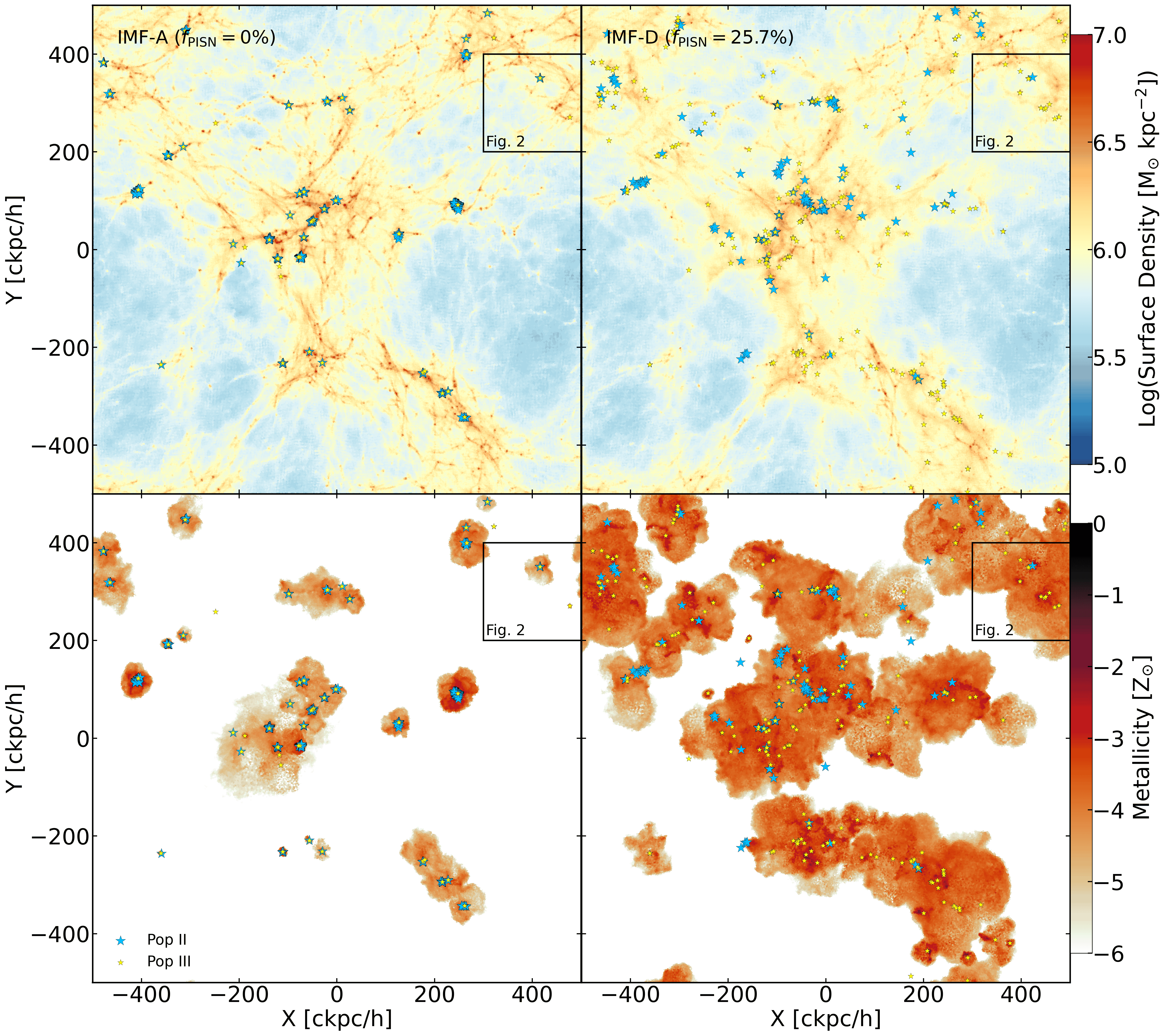}
\caption{\textbf{PISN mechanical feedback reshapes the spatial distribution of early stellar populations.} Gas surface density (top) and mass-weighted stellar metallicity (bottom) projections of the full $1\,c{\rm Mpc}/h$ simulation volume at $z = 10$ for IMF-A ($f_{\rm PISN} = 0\%$, left) and IMF-D ($f_{\rm PISN} = 25.7\%$, right). Cyan and yellow stars mark Pop~II and Pop~III star particles, respectively. In IMF-A, stars cluster tightly around the densest nodes of the cosmic web. In IMF-D, stars of both populations appear across a spatially extended, metal-enriched medium, many far from prominent density peaks. The solid box indicates the region examined in Fig.~\ref{fig2}.}
\label{fig1}
\end{figure}

Fig.~\ref{fig1} compares the gas surface density and mass-weighted stellar metallicity across the full 1 comoving $\mathrm{Mpc}/h$ simulation volume at $z = 10$ for our two extreme models, IMF-A ($f_{\rm PISN} = 0\%$) and IMF-D ($f_{\rm PISN} \approx 26\%$). In IMF-A, both Pop~II and Pop~III stars cluster tightly around the densest nodes of the cosmic web. Pop~II stars form in close proximity to Pop~III stars, consistent with the standard picture in which Pop~III supernovae enrich the surrounding gas and trigger second-generation star formation within the same halo \citep{wise12}. Metal-enriched regions remain compact, confined to the immediate vicinity of star-forming sites.

\begin{figure}
\centering
\includegraphics[width=\textwidth]{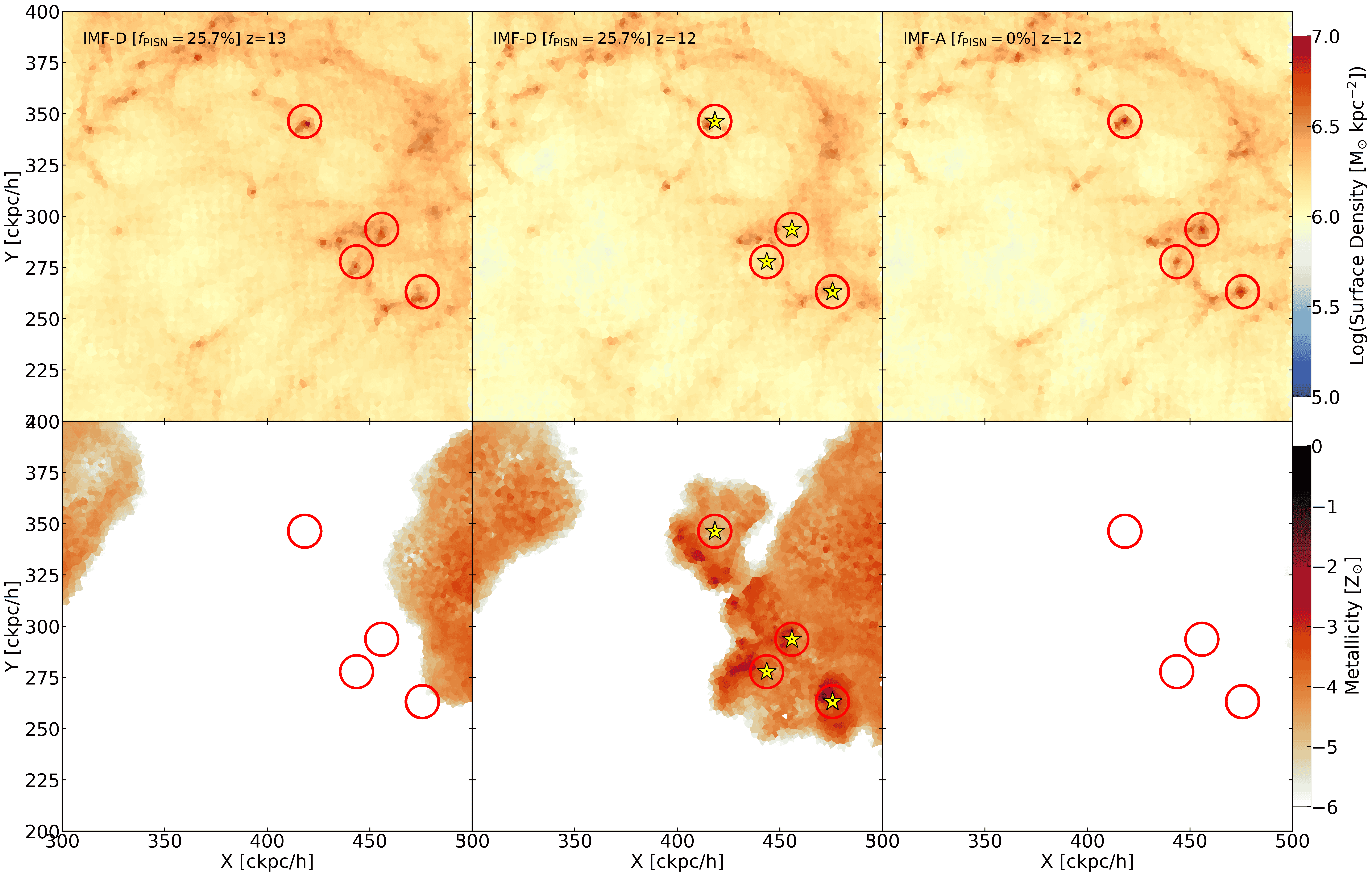}
    \caption{\textbf{A PISN blast wave compresses pre-existing dense structures and triggers Pop~III star formation.} Gas surface density (top) and mass-weighted metallicity (bottom) projections of the boxed region in Fig.~\ref{fig1} at three epochs. Red circles mark pre-existing dense structures identified before the blast wave arrives; yellow stars mark Pop~III star particles. \textit{Left:} IMF-D at $z = 13$, before the PISN blast wave reaches the region; dense structures are present but no stars have formed. \textit{Middle:} IMF-D at $z = 12$, after the blast wave has swept through and deposited metal-enriched gas. Several Pop~III stars have formed at the locations of the pre-existing dense structures, indicating that the blast wave compressed them to trigger gravitational collapse, while the metallicity of the collapsing gas remains below the critical threshold ($Z_\mathrm{crit} \sim 10^{-4}\,Z_\odot$) for Pop~II star formation. \textit{Right:} The same region in IMF-A at $z = 12$, which contains neither metals nor stars despite hosting similar dense structures, confirming that star formation here is triggered by the blast wave rather than by cosmological collapse alone.}
 \label{fig2}
\end{figure}

IMF-D shows a markedly different morphology. The gas density structure appears smoother, with less pronounced density peaks, and stellar populations of both types are dispersed across a much wider volume. Pop~II stars are no longer preferentially found near Pop~III stars, and many stars of both populations reside in low-density regions away from prominent structures. The metallicity maps in the bottom panels show a similar contrast. Enriched regions in IMF-A remain as isolated pockets around star-forming sites, while in IMF-D they form large interconnected bubbles, tracing the extent of PISN-driven blast waves. A number of stars appear far from any dense site where star formation is normally confined, raising the question of how they came to be there. The solid box highlights a particularly striking example. This region contains neither stars nor metals in IMF-A, yet in IMF-D it hosts several Pop~III stars embedded in metal-enriched gas, suggesting that the blast wave itself may have triggered their formation. The time evolution of the boxed region is examined in Fig.~\ref{fig2}.

Fig.~\ref{fig2} shows the time evolution of the boxed region in IMF-D alongside the same region in IMF-A at matched redshift. The top row shows the gas surface density and the bottom row shows the mass-weighted metallicity. At $z = 13$ (left column), the PISN blast wave has not yet reached this region. The surface density map reveals several pre-existing dense structures (red circles), but no Pop~III stars are present. By $z = 12$ (middle column), the blast wave has swept through the region, as traced by the arrival of metal-enriched gas in the metallicity map. Several Pop~III stars have now formed at the locations of these pre-existing dense structures, consistent with shock compression triggering gravitational collapse. That these newly formed stars are Pop~III rather than Pop~II indicates that the metallicity of the collapsing gas remains below the critical threshold for the Pop~III to Pop~II transition, despite being embedded in an enriched medium. In contrast, the same region in IMF-A at $z = 12$ (right column) contains neither metals nor stars, despite hosting similar dense structures in its surface density map, confirming that star formation here is triggered by the blast wave rather than by cosmological collapse alone by this redshift.

\begin{figure*}
  \centering
  \begin{subfigure}[t]{0.8\textwidth}
    \caption{}
    \includegraphics[width=\textwidth]{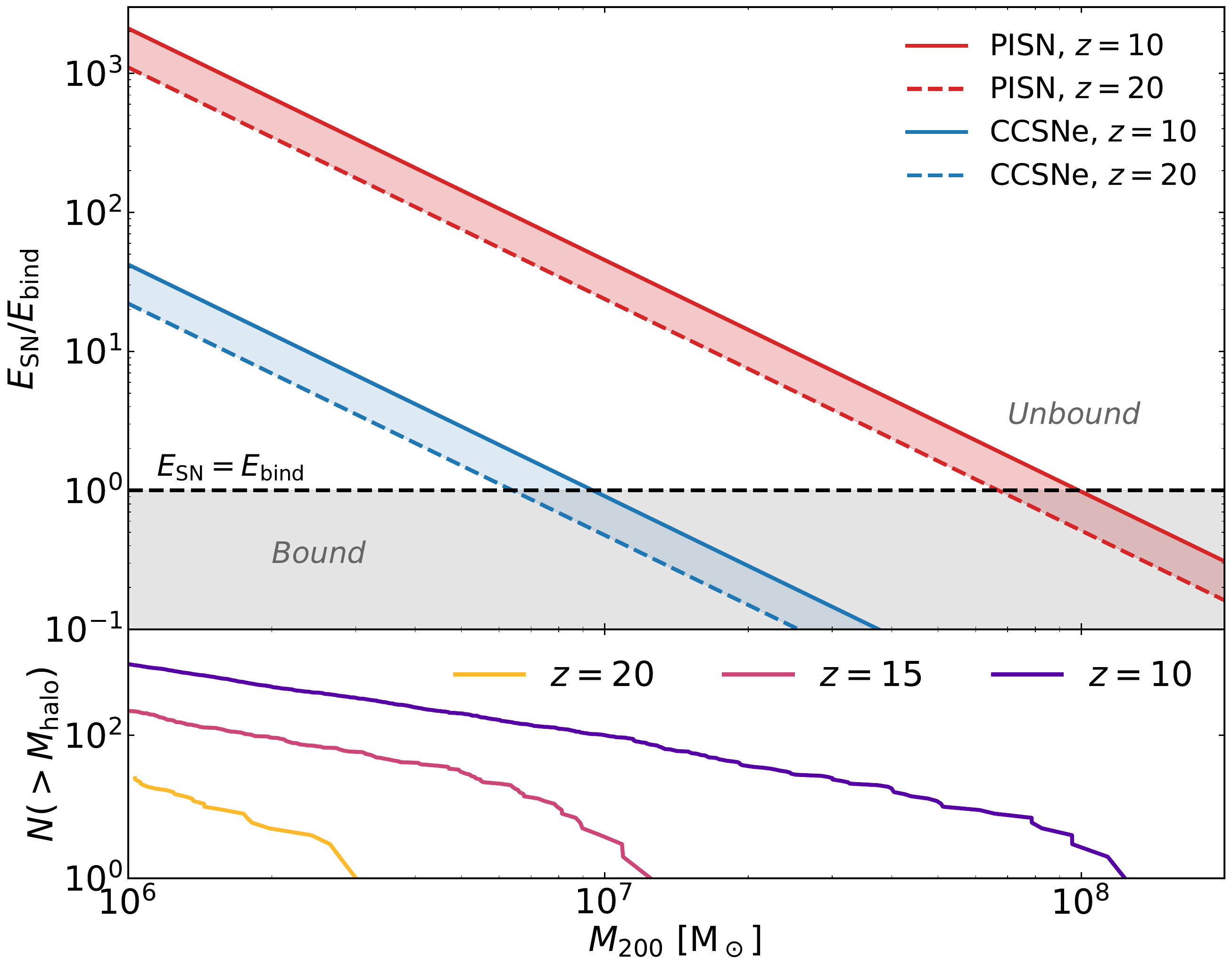}
    \label{fig3a}
  \end{subfigure}\\[6pt]
  \begin{subfigure}[t]{\textwidth}
    \caption{}
    \includegraphics[width=\textwidth]{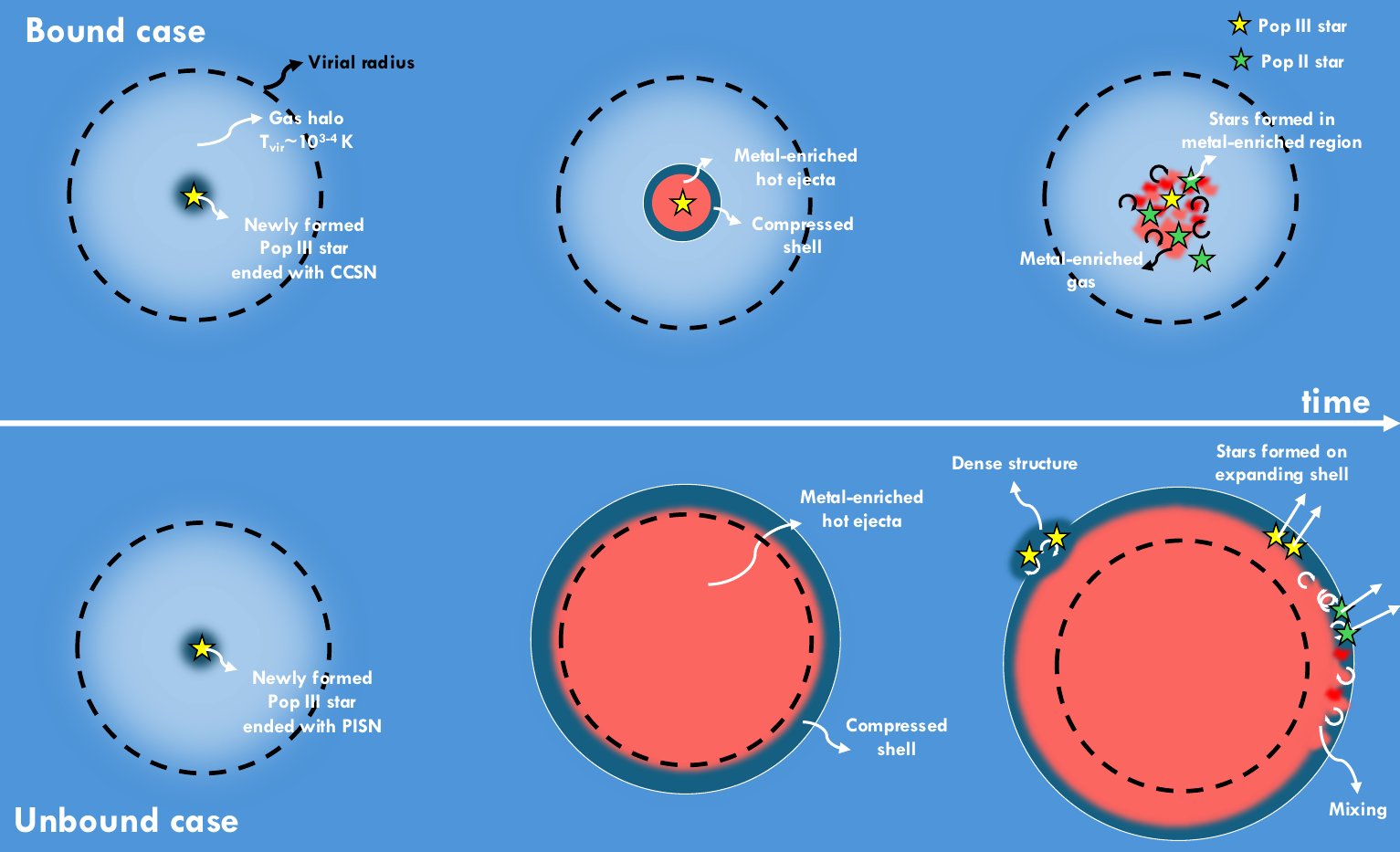}
    \label{fig3b}
  \end{subfigure}
  \caption{\textbf{Unbound PISN blast waves enhance Pop~III formation instead of seeding Pop~II.} \textbf{(a)} Top: ratio of supernova explosion energy to halo binding energy as a function of halo mass for PISNe (red) and CCSNe (blue) at $z = 10$ (solid) and $z = 20$ (dashed). The horizontal line marks $E_{\rm SN} = E_{\rm bind}$. CCSNe become bound above $\sim 10^7\,M_\odot$, while PISNe remain unbound across nearly the entire minihalo population. Bottom: cumulative halo mass function from the simulation at $z = 20$, 15, and 10. \textbf{(b)} Schematic of the two evolutionary pathways. In the bound case (top), the blast wave decelerates within the virial radius, and enriched ejecta cool and form Pop~II stars in situ. In the unbound case (bottom), the blast wave escapes the host halo and compresses pre-existing dense structures, triggering new Pop~III star formation.}\label{fig3}
\end{figure*}

The distinct outcomes of PISN and CCSN feedback can be understood from the ratio of the supernova explosion energy ($E_{\rm SN}$) to the gas binding energy of the host halo ($E_{\rm bind}$). Fig.~\ref{fig3}a (top panel) shows $E_{\rm SN}/E_{\rm bind}$ as a function of halo mass for both PISNe and CCSNe at $z = 10$ and $z = 20$, and the bottom panel shows the cumulative halo mass function measured from our simulations. For CCSNe ($E_{\rm SN} \sim 10^{51}\,{\rm erg}$), $E_{\rm SN}/E_{\rm bind}$ reaches unity at a halo mass of approximately $10^7\,{\rm M_\odot}$. Halos above this mass can gravitationally retain the blast wave and its enriched ejecta, allowing the shocked gas to cool, recollapse, and form Pop~II stars within the same halo. The halo mass function from our simulations shows that the most massive halo exceeds this scale by $z \sim 15$, and by $z = 10$ tens of halos have grown above $10^7\,{\rm M_\odot}$. CCSNe in these halos therefore follow the standard chemical enrichment pathway, in which supernova ejecta are retained locally and drive the Pop~III-to-Pop~II transition in situ. PISNe release 10--100 times more kinetic energy, pushing the mass at which $E_{\rm SN}/E_{\rm bind}$ reaches unity to $\sim 10^8\,{\rm M_\odot}$. Even at $z = 10$, only the most massive halos in the simulation approach this scale, so nearly every PISN event disrupts its host halo entirely. The enriched ejecta are instead dispersed over large volumes at densities too low to cool and collapse. The $E_{\rm SN}/E_{\rm bind}$ curves shift only weakly between $z = 20$ and $z = 10$, confirming that this result is insensitive to redshift. As structure grows, CCSNe become progressively confined within their host halos, while PISNe remain unbound across nearly the entire minihalo population at all redshifts probed by our simulations.

Fig.~\ref{fig3}b illustrates the two evolutionary pathways corresponding to these regimes. In the bound case, the blast wave decelerates within the virial radius of the host halo. The compressed shell and enriched ejecta remain gravitationally confined, allowing the gas to cool, mix with the surrounding medium, and eventually form Pop~II stars within the same halo. In the unbound case, the blast wave exceeds the escape velocity and expands well beyond the virial radius, carrying the enriched ejecta into the surrounding intergalactic medium. As the blast wave expands, it can sweep over and compress pre-existing dense structures in the surrounding medium, pushing them past the threshold for gravitational collapse and triggering new star formation. Previous high-resolution simulations have shown that metals from external supernovae mix less efficiently into the dense cores of neighbouring structures than into their diffuse outer layers~\citep{chen17, magg22}. In our simulations, the metallicity of the compressed gas remains below the critical threshold ($Z_\mathrm{crit} \sim 10^{-4}\,Z_\odot$) for the Pop~III to Pop~II transition, and the triggered stars form through the primordial cooling channel as Pop~III, consistent with Fig.~\ref{fig2}.

\begin{figure}
\centering
\includegraphics[width=\textwidth]{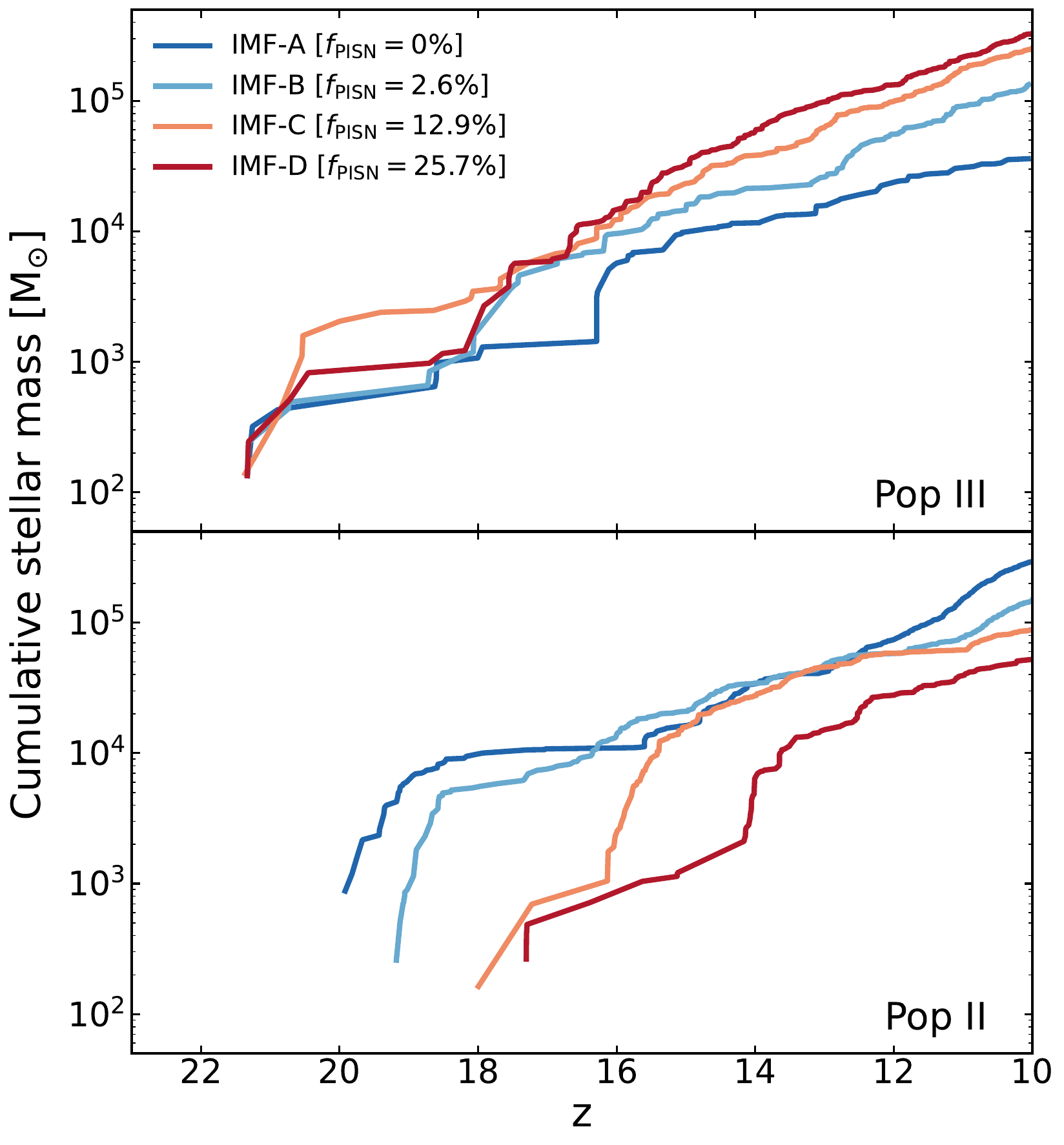}
\caption{\textbf{PISN fraction controls the Pop~III and Pop~II stellar mass budget.} Cumulative stellar mass as a function of redshift for Pop~III (top) and Pop~II (bottom) stars across four IMF models with PISN fractions ranging from 0\% (IMF-A) to 25.7\% (IMF-D). At $z = 10$, Pop~III stellar mass in IMF-D exceeds that in IMF-A by nearly an order of magnitude, while Pop~II stellar mass is lower by a factor of ${\sim}6$. These trends are consistent across three independent initial conditions (Extended Data Fig.~\ref{fig:ext_ic}).}\label{fig4}
\end{figure}

Fig.~\ref{fig4} quantifies the cumulative impact of PISN feedback on the stellar mass budget. The top and bottom panels show the cumulative stellar mass as a function of redshift for Pop~III and Pop~II stars, respectively, across all four IMF models. As the PISN fraction increases from 0\% to $\sim$26\%, the total Pop~III stellar mass at $z = 10$ rises by nearly an order of magnitude. This increase cannot be explained by the IMF difference alone. If PISNe only disrupted their host halos without triggering new star formation, the Pop~III stellar mass would decrease or remain unchanged with increasing PISN fraction. The observed enhancement indicates that PISNe systematically trigger new Pop~III formation, consistent with the mechanism described in Fig.~\ref{fig3}b. Since a fraction of these newly formed Pop~III stars will themselves explode as PISNe, this process constitutes a positive feedback loop that sustains Pop~III star formation. By contrast, the total Pop~II stellar mass at $z = 10$ is lower by a factor of $\sim$6 in IMF-D than in IMF-A. This suppression occurs despite a larger volume of gas being enriched above the critical metallicity in PISN-rich models (Extended Data Fig.~\ref{fig:ext_volfilling}), indicating that mechanical feedback from PISNe dominates over the chemical enrichment produced by PISNe. A PISN fraction as low as $\sim$3\% (IMF-B) already produces a measurable enhancement in Pop~III formation and reduction in Pop~II formation relative to the PISN-free case, showing that the stellar mass budget is sensitive to PISNe even when only a small minority of Pop~III stars die as PISNe. These trends are consistent across all three simulations with independent initial conditions, confirming that they are driven by the PISN fraction rather than by cosmic variance.

\section{Discussion}\label{sec:discussion}

Our results reveal a fundamental coupling between the Pop~III star formation rate density and the Pop~III initial mass function through PISN mechanical feedback. This coupling operates as a positive feedback loop in which PISN blast waves that escape their host halos compress neighbouring pristine gas, triggering new Pop~III star formation, a fraction of which will itself produce PISNe that repeat the cycle (Figs.~\ref{fig2}-\ref{fig4}). Because this mechanism creates new star formation sites at locations that would not otherwise form stars, it enhances the instantaneous Pop~III star formation rate beyond merely extending the duration of the Pop~III phase. Current predictions of Pop III observational signatures, including 21 cm constraints on the Pop III IMF \citep{GJ25} and PISN detection rates for JWST and Roman \citep{wiggins24, venditti24}, do not account for the triggering of new star formation in neighbouring halos by PISN blast waves, and may therefore underestimate the Pop III star formation rate density for IMFs with non-negligible PISN fractions.

Accounting for this coupling in models of early star formation would widen the predicted gap in Pop~III observational signatures between IMFs with and without significant PISN fractions, strengthening the ability of 21 cm observations and PISN searches to discriminate among competing scenarios for the primordial stellar mass distribution. The resulting paradox, that PISNe suppress the Pop~II star formation they are expected to promote, arises because mechanical feedback from PISNe dominates over their chemical enrichment, and this dominance increases with the PISN fraction (Extended Data Fig. \ref{fig:ext_volfilling}).

\section{Methods}\label{sec:method}

We perform cosmological radiation-hydrodynamical simulations using the moving-mesh code \textsc{AREPO} \citep{springel10}, employing the Pop~III + Pop~II subgrid framework described in detail in \cite{zhu26}. This framework integrates primordial non-equilibrium chemistry, metal-line cooling, IMF-sampled stellar evolution with Poisson-sampled supernova feedback, approximate Lyman-Werner and ionizing radiation transport, and turbulent metal mixing. In this work, we extend the framework by varying the Pop~III initial mass function across four models with different pair-instability supernova fractions, and by incorporating the PISN feedback channel, which was not included in \cite{zhu26}. Below we describe the IMF models, the stellar evolution and PISN feedback implementation, and the simulation setup. The four IMFs are shown in Extended Data Fig. \ref{fig:ext_imf}.

The Pop~III initial mass function remains highly uncertain \citep{klessen23}. To bracket this uncertainty, we adopt two representative IMFs as endpoints and construct intermediate models by linear combination. The first is the IMF from \cite{jaura22}, derived from radiation-hydrodynamical simulations of Pop~III star formation in a fragmenting accretion disk, spanning a mass range of $1$--$100\,M_\odot$ and producing no PISNe. The second is from \cite{hirano14}, based on a suite of cosmological simulations following the formation of over one hundred first stars, spanning $10$--$500\,M_\odot$ and extending well into the PISN mass window. Both IMFs share the functional form
\begin{equation}
\Phi(M) = \frac{dN}{dM} = A\,\exp\!\left(-a\,M^{-b}\right)\,M^{-c},
\end{equation}
with parameters listed in Table~\ref{tab:imf_params}. Each IMF is independently normalized to unit total mass, $\int M\,\Phi(M)\,dM = 1$. We construct four models by mixing these two IMFs with different weights: $\Phi_{\rm mix}(M) = w_1\,\Phi_{\rm Jaura}(M) + w_2\,\Phi_{\rm Hirano}(M)$, where each IMF contributes zero outside its defined mass range, and the resulting mixture is automatically normalized to unit mass. We define the PISN fraction $f_{\rm PISN}$ as the number fraction of stars in the $140$--$260\,M_\odot$ range, $f_{\rm PISN} \equiv \int_{140}^{260}\Phi_{\rm mix}\,dM\,/\,\int\Phi_{\rm mix}\,dM$. The four models and their properties are summarised in Table~\ref{tab:imf_models}.

Extending the Pop~III IMF to $500\,M_\odot$ introduces the pair-instability supernova channel, which was not included in \cite{zhu26}. Stars in the mass range $10$--$25\,M_\odot$ explode as core-collapse supernovae with a canonical energy of $E_{\rm SN} = 10^{51}\,\rm erg$; stars with $25$--$140\,M_\odot$ and $260$--$500\,M_\odot$ collapse directly into black holes with negligible energy release; and stars below $10\,M_\odot$ have lifetimes exceeding the duration of our simulations and produce no feedback. Stars in the mass range $140$--$260\,M_\odot$ die as PISNe, for which we adopt a fixed explosion energy of $E_{\rm PISN} = 5\times10^{52}\,\rm erg$, representative of the middle of the PISN mass range \citep{hw02}. The metal yields for each PISN event are interpolated from the mass-dependent tables of \cite{hw02} according to the progenitor mass at the time of explosion. The numerical implementation of energy and mass injection, including Poisson sampling of discrete supernova events and the resolved/unresolved coupling scheme, follows the method described in \cite{zhu26} for both CCSNe and PISNe.

When a gas cell satisfies the Pop~III star formation criteria described in \cite{zhu26}, the newly formed star particle is probabilistically assigned to one of the stellar-fate segments (1--140 ${\rm M_{\odot}}$ or 140-500 ${\rm M_{\odot}}$) according to the mass fraction each segment contributes to the mixed IMF. The subsequent evolution of each particle, including its radiative feedback, supernova energy release, and metal yield injection, is then governed by the IMF sub-distribution of its assigned segment. This scheme is statistically equivalent to sampling from the full mixed IMF while ensuring that each supernova event is injected as a discrete, isolated explosion.

All simulations are performed in a periodic box with a comoving side length of $1\, c{\rm Mpc}/h$, evolving from $z=127$ to $z=10$. The fiducial resolution employs $2\times256^3$ dark matter particles and gas cells, corresponding to mass resolutions of $\sim6000\,M_\odot$ for dark matter and $\sim1075\,M_\odot$ for gas, with Jeans refinement reaching a minimum gas cell mass of $\sim10\,M_\odot$ (see \cite{zhu26} for details). For each of the four IMF models, we run three simulations with independent initial conditions (IC0, IC1, IC2) to assess the impact of cosmic variance, yielding twelve fiducial runs in total. We additionally perform high-resolution convergence tests for the two extreme models (IMF-A and IMF-D) using $2\times448^3$ particles ($m_{\rm DM}\sim1.88\times10^3\,M_\odot$), as well as robustness tests varying the Pop~III star formation density threshold and the Jeans factor. The results are robust to these variations (Extended Data Figs.~\ref{fig:ext_resolution}--\ref{fig:ext_mixing}). The full simulation suite is summarized in Table~\ref{tab:simulations}.

\begin{table}
\centering
\caption{Parameters of the two Pop~III IMF fitting functions adopted in this work. 
Both follow $\Phi(M) = A\,\exp(-a\,M^{-b})\,M^{-c}$.}
\label{tab:imf_params}
\begin{tabular}{lccccc}
\hline
IMF & $A$ & $a$ & $b$ & $c$ & Mass range [$M_\odot$] \\
\hline
Jaura+22  & $3.217\times10^{-2}$ & 2.1419 & 0.3920 & 1.1670 & 1--100 \\
Hirano+14 & $7.31\times10^{-5}$  & 706.67 & 2.1432 & 0.3875 & 10--500 \\
\hline
\end{tabular}
\end{table}

\begin{table}
\centering
\caption{The four Pop~III IMF models used in this work. 
$w_1$ and $w_2$ are the weights for the \cite[Jaura et al. (2022)]{jaura22} and \cite[Hirano et al. (2014)]{hirano14} components, 
respectively. $f_{\rm PISN}$ is the number fraction of stars 
in the $140$--$260\,M_\odot$ range.}
\label{tab:imf_models}
\begin{tabular}{lcccc}
\hline
Model & $w_1$ (Jaura) & $w_2$ (Hirano) & $f_{\rm PISN}$ [\%] \\
\hline
IMF-A & 1.0 & 0.0 & 0 \\
IMF-B & 0.5 & 0.5 & 2.6 \\
IMF-C & 0.1 & 0.9 & 12.9 \\
IMF-D & 0.0 & 1.0 & 25.7 \\
\hline
\end{tabular}
\end{table}

\begin{table*}
\centering
\caption{Summary of simulations performed in this work. All simulations use a 
periodic box of $1\,\rm cMpc/h$ and evolve from $z=127$ to $z=10$. The fiducial 
resolution employs $2\times256^3$ particles. See \cite{zhu26} for details 
of the resolution levels.}
\label{tab:simulations}
\begin{tabular}{llcccc}
\hline
Run name & IMF model & $f_{\rm PISN}$ [\%] & Initial conditions & Resolution & Notes \\
\hline
A-IC0 & IMF-A & 0    & IC0 & Fiducial & \\
A-IC1 & IMF-A & 0    & IC1 & Fiducial & \\
A-IC2 & IMF-A & 0    & IC2 & Fiducial & \\
B-IC0 & IMF-B & 2.6  & IC0 & Fiducial & \\
B-IC1 & IMF-B & 2.6  & IC1 & Fiducial & \\
B-IC2 & IMF-B & 2.6  & IC2 & Fiducial & \\
C-IC0 & IMF-C & 12.9 & IC0 & Fiducial & \\
C-IC1 & IMF-C & 12.9 & IC1 & Fiducial & \\
C-IC2 & IMF-C & 12.9 & IC2 & Fiducial & \\
D-IC0 & IMF-D & 25.7 & IC0 & Fiducial & \\
D-IC1 & IMF-D & 25.7 & IC1 & Fiducial & \\
D-IC2 & IMF-D & 25.7 & IC2 & Fiducial & \\
\hline
A-IC0-HR & IMF-A & 0    & IC0 & High & Resolution test \\
D-IC0-HR & IMF-D & 25.7 & IC0 & High & Resolution test \\
\hline
A-IC0-nth  & IMF-A & 0    & IC0 & Fiducial & $n_{\rm th,III}=10\,\rm cm^{-3}$ \\
D-IC0-nth  & IMF-D & 25.7 & IC0 & Fiducial & $n_{\rm th,III}=10\,\rm cm^{-3}$ \\
A-IC0-fJ   & IMF-A & 0    & IC0 & Fiducial & $f_J=0.8$ \\
D-IC0-fJ   & IMF-D & 25.7 & IC0 & Fiducial & $f_J=0.8$ \\
\hline
\end{tabular}
\end{table*}

\backmatter

\section*{Acknowledgements}
We thank Volker Springel for kindly authorizing us the \textsc{arepo} code. We acknowledge support from the National Natural Science Foundation of China (Grant No. 12588202 and 12603014) and the National Key Research and Development Program of China (Grant No. 2023YFB3002500).

\section*{Author contributions}
B.Z. discovered the unexpected effect, developed the simulation framework, designed and performed simulations, and carried out the analysis.
L.G. initially conceived and supervised the project.
Both authors contributed to the interpretation 
and writing of the manuscript.

\section*{Competing interests}
The authors declare no competing interests.

\section*{Data availability}
The simulation data that support the findings 
of this study are available from the corresponding 
author upon reasonable request.

\section*{Code availability}
The simulations were performed with the moving-mesh code AREPO \citep{springel10, weinberger2020}, the public version of which is available at https://github.com/dnelson86/arepo. The Pop III + Pop II subgrid framework, including the PISN feedback channel introduced in this work, is built upon the implementation described in \cite{zhu26} and is available from the corresponding author upon reasonable request.

\bibliography{sn-bibliography}


\renewcommand{\figurename}{Extended Data Fig.}
\setcounter{figure}{0}

\begin{figure}
\centering
\includegraphics[width=0.75\textwidth]{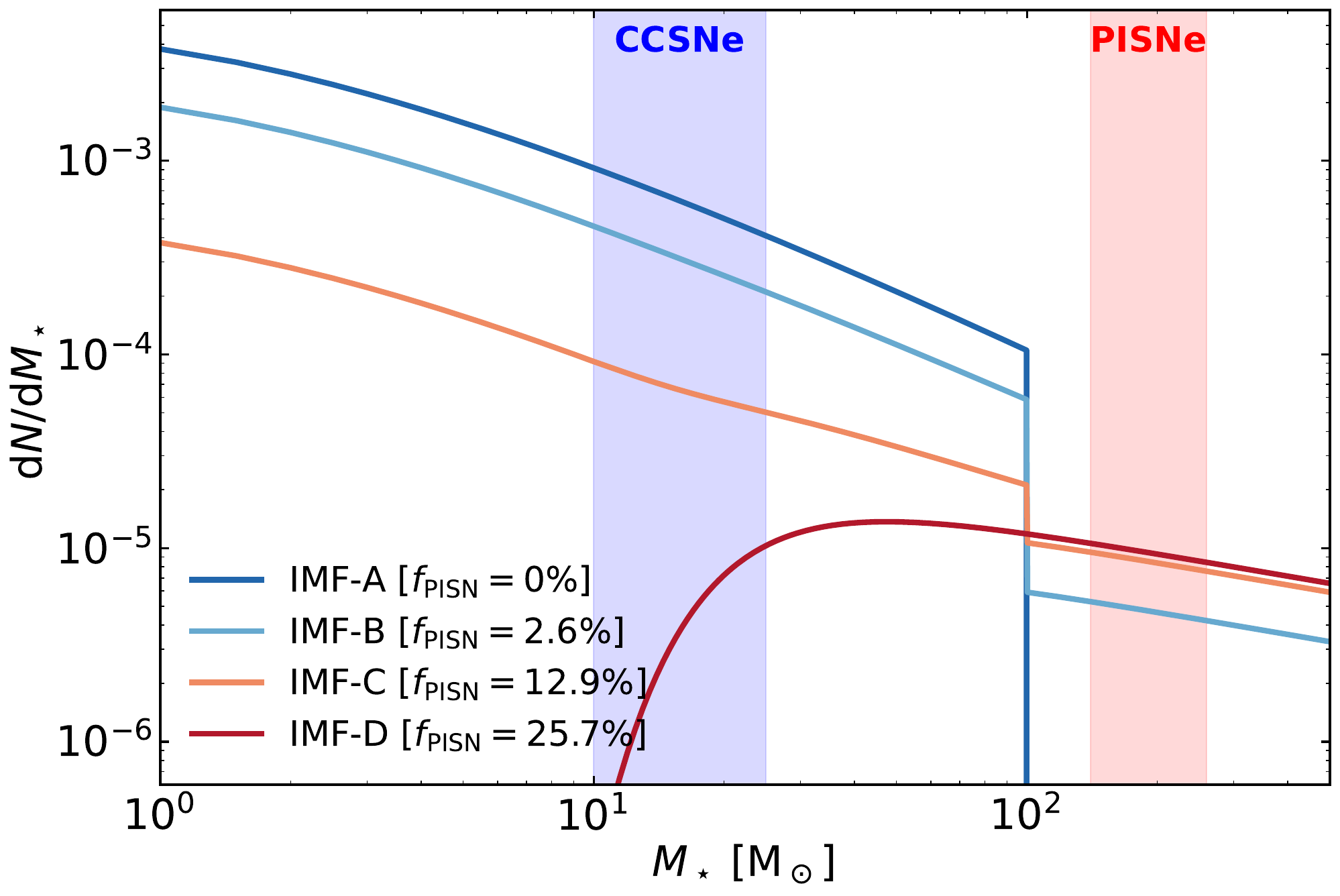}
\caption{\textbf{The four Pop~III IMFs adopted in this work.} Each model spans a different mass range, producing PISN fractions ($f_{\rm PISN}$) from $0\%$ (IMF-A) to $25.7\%$ (IMF-D). The blue and red shaded regions indicate the mass ranges for core-collapse supernovae ($10$--$25\,M_\odot$) and pair-instability supernovae ($140$--$260\,M_\odot$), respectively. IMF-A is truncated at $100\,M_\odot$ and produces no PISNe, while IMF-D extends to $500\,M_\odot$ with a substantial fraction of stars in the PISN range.}
\label{fig:ext_imf}
\end{figure}

\begin{figure}
\centering
\includegraphics[width=0.75\textwidth]{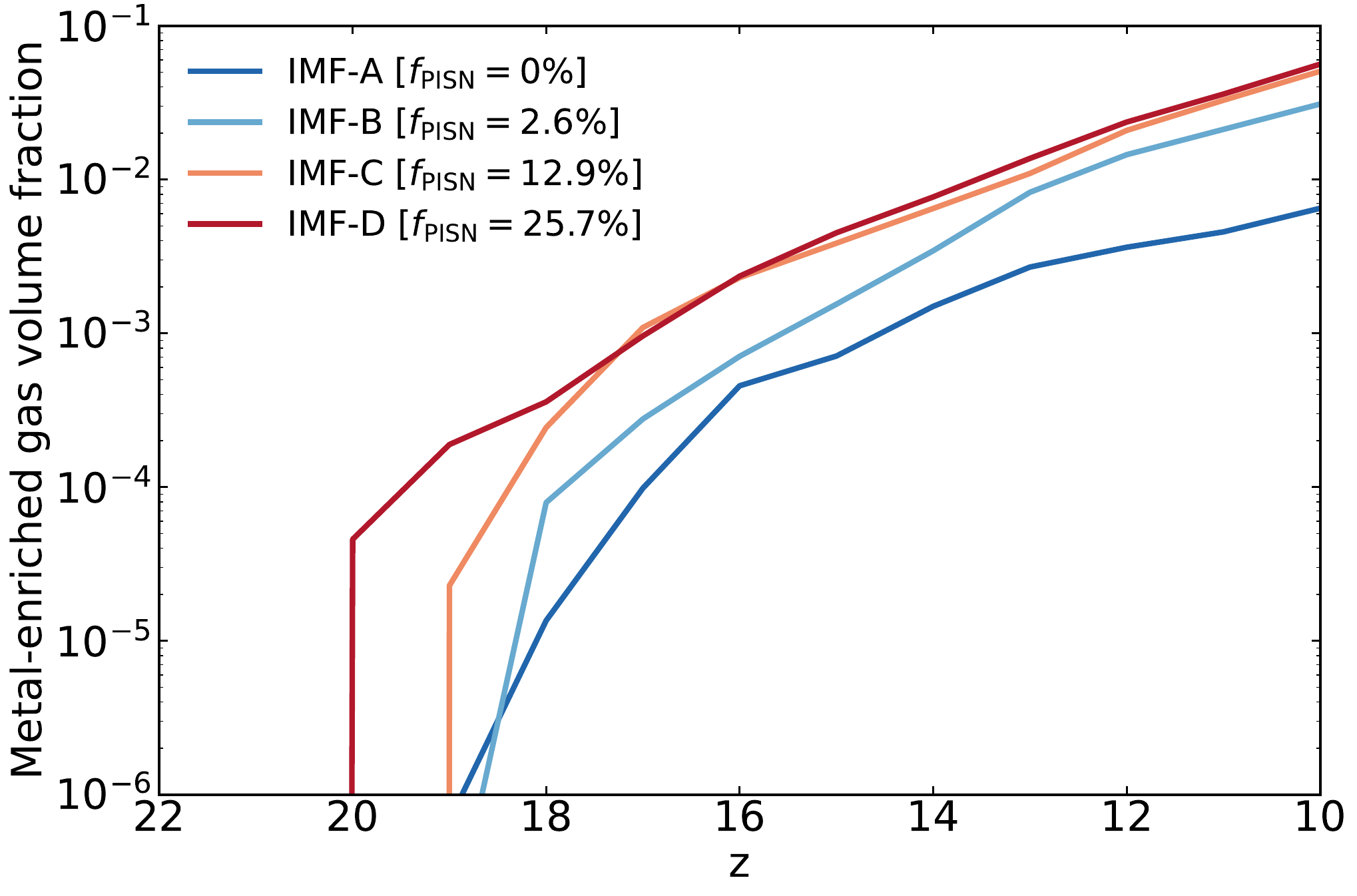}
\caption{\textbf{PISN-rich models enrich a larger gas volume but produce fewer Pop~II stars.} Time evolution of the volume filling fraction of metal-enriched gas ($Z >10^{-4}\,Z_\odot$) for all four IMF models. Higher PISN fractions lead to earlier onset and larger extent of metal enrichment. Despite this, IMF-D produces the least Pop~II stellar mass (Fig.~\ref{fig4}), indicating that PISN blast waves disperse enriched gas too efficiently for it to cool and collapse, while simultaneously compressing pristine gas to trigger new Pop~III star formation.}
\label{fig:ext_volfilling}
\end{figure}

\begin{figure}
\centering
\includegraphics[width=0.75\textwidth]{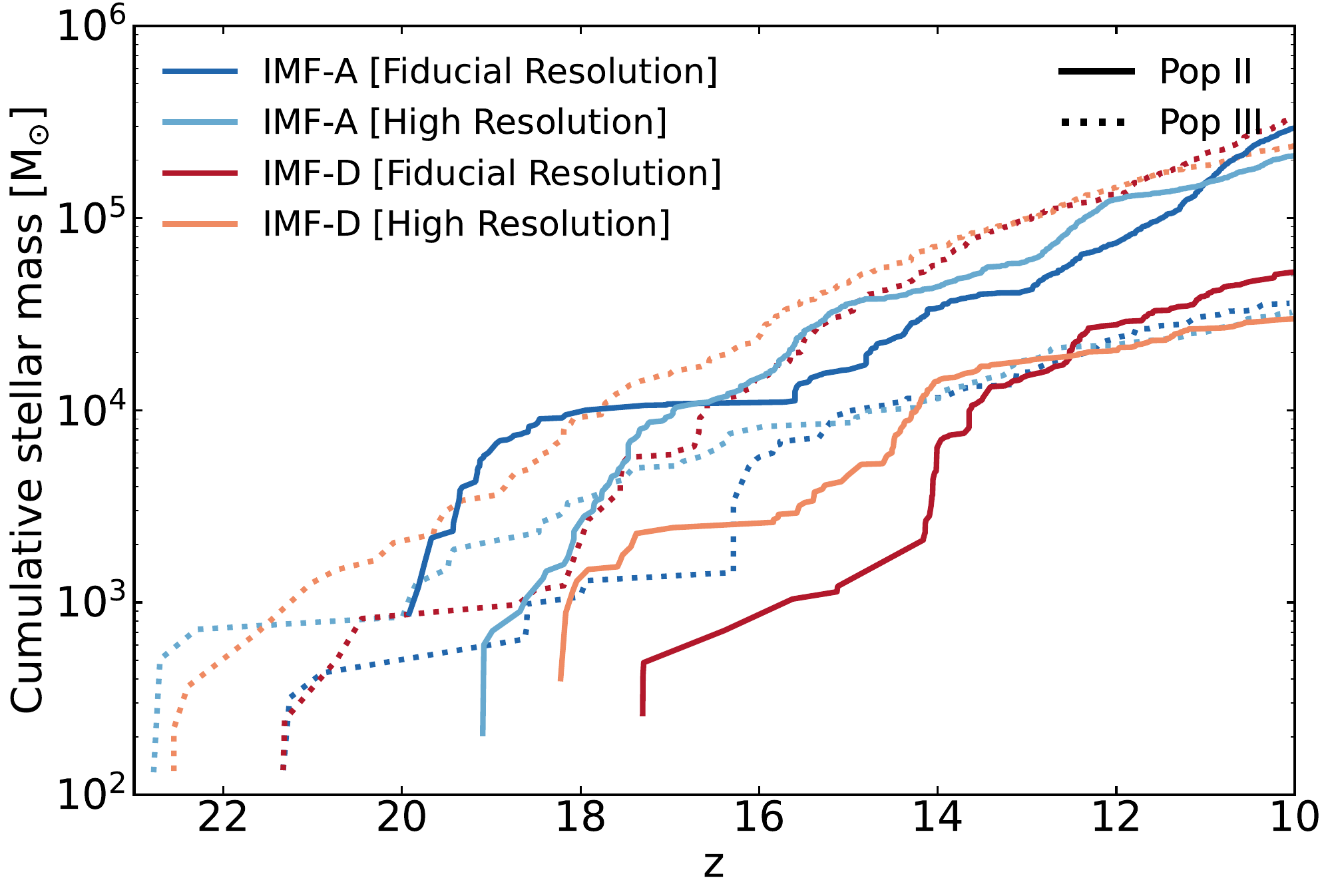}\\[6pt]
\caption{\textbf{Results are robust to numerical resolution.} Cumulative stellar mass as a function of redshift. We compare the fiducial resolution with a higher resolution run. The systematic difference between IMF-A ($f_{\rm PISN}=0\%$) and IMF-D ($f_{\rm PISN}\approx26\%$) is preserved at both resolution levels, confirming that the effect of PISN mechanical feedback is numerically converged.}
\label{fig:ext_resolution}
\end{figure}

\begin{figure}
\centering
\includegraphics[width=0.75\textwidth]{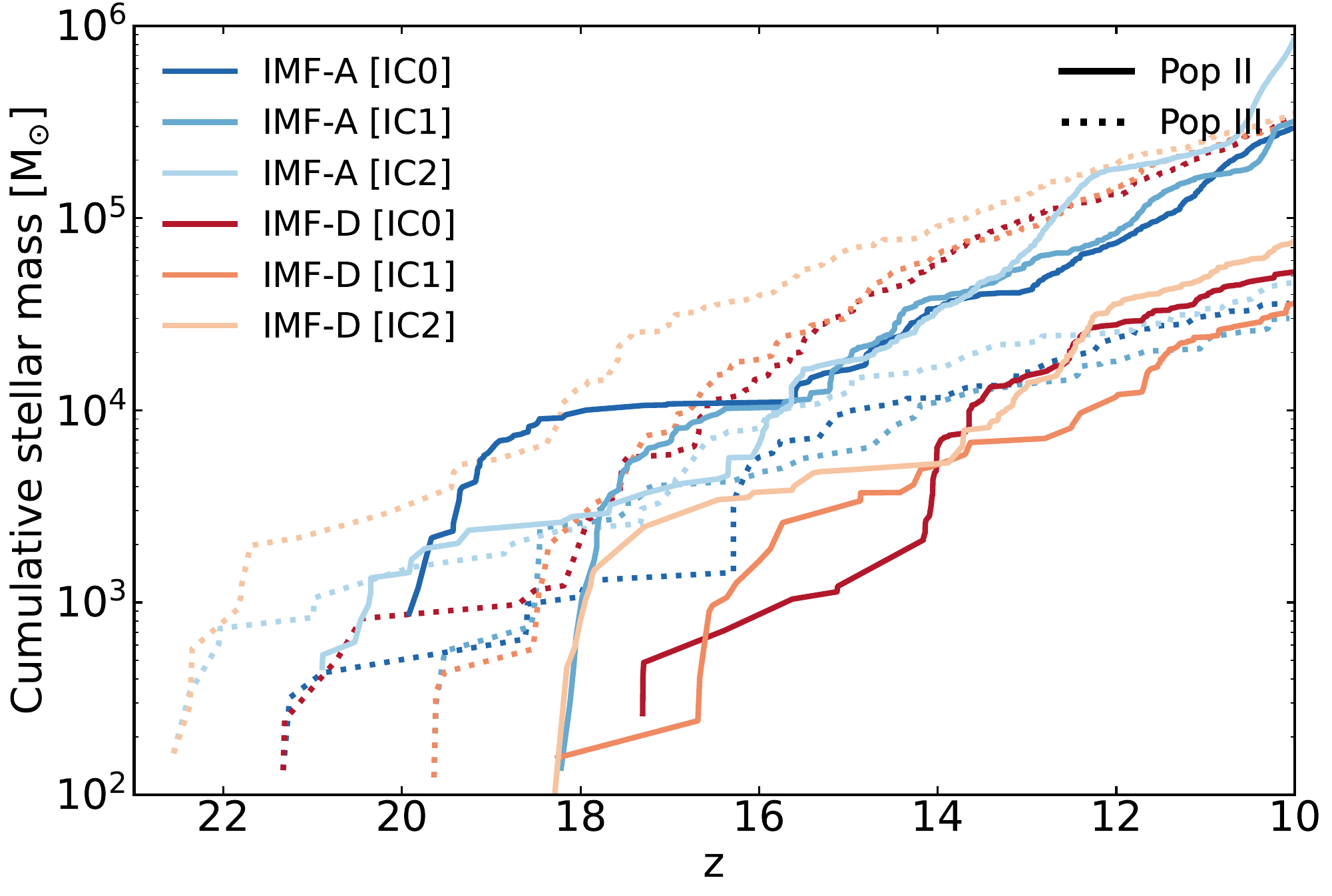}\\[6pt]

\caption{\textbf{Results are robust to variations in initial 
conditions.} Cumulative stellar mass as a function of redshift for three independent initial conditions (IC0, IC1, IC2). While individual star formation histories vary across realisations, the separation between IMF-A and IMF-D remains consistent in all cases, demonstrating that the effect of PISN mechanical feedback is driven by the IMF rather than by cosmic variance.}
\label{fig:ext_ic}
\end{figure}

\begin{figure}
\centering
\includegraphics[width=0.75\textwidth]{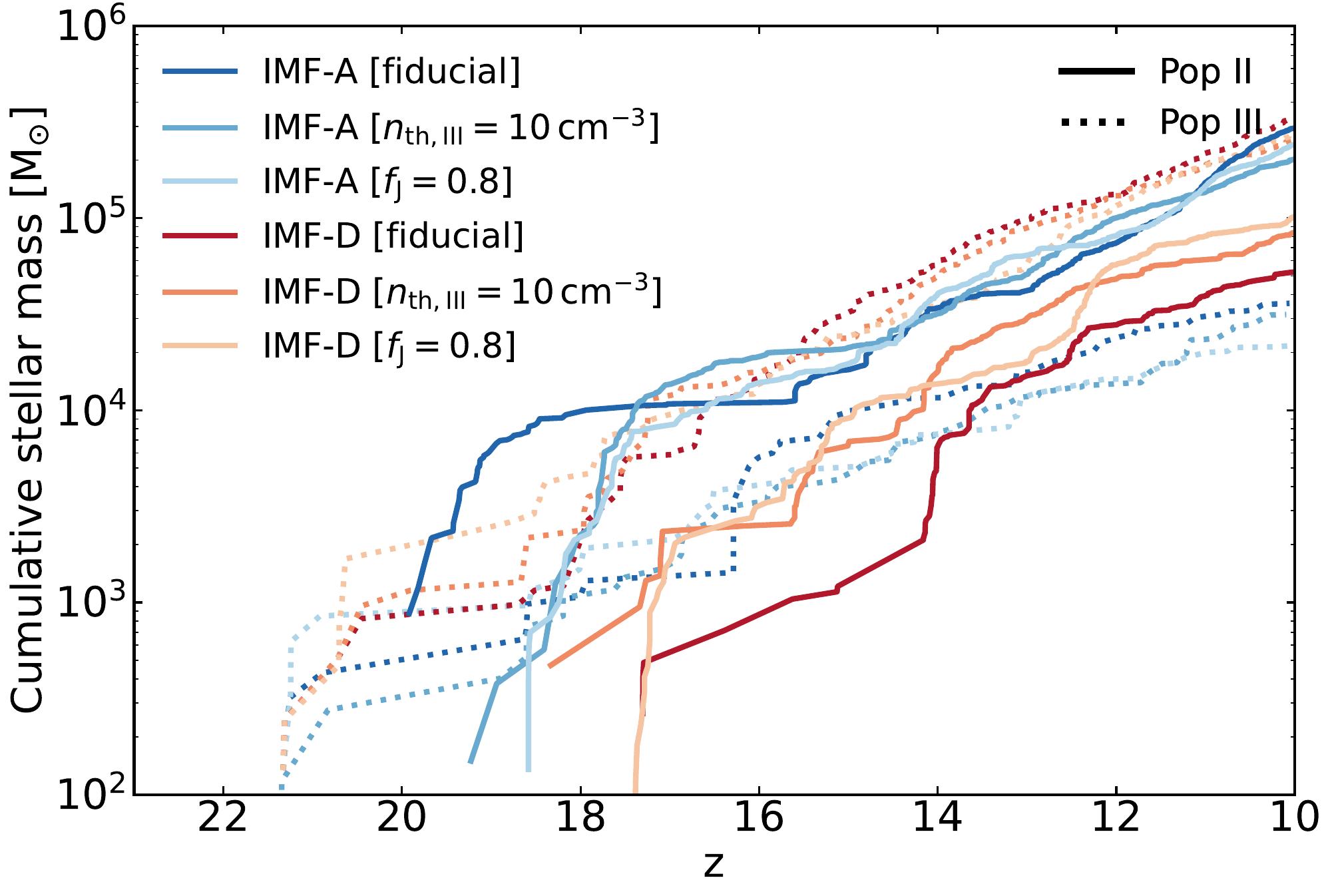}
\caption{\textbf{Results are robust to variations in the star formation density threshold.} Cumulative stellar mass as a function of redshift. The systematic difference between IMF-A and IMF-D is preserved across all threshold variants.}
\label{fig:ext_threshold}
\end{figure}

\begin{figure}
\centering
\includegraphics[width=0.75\textwidth]{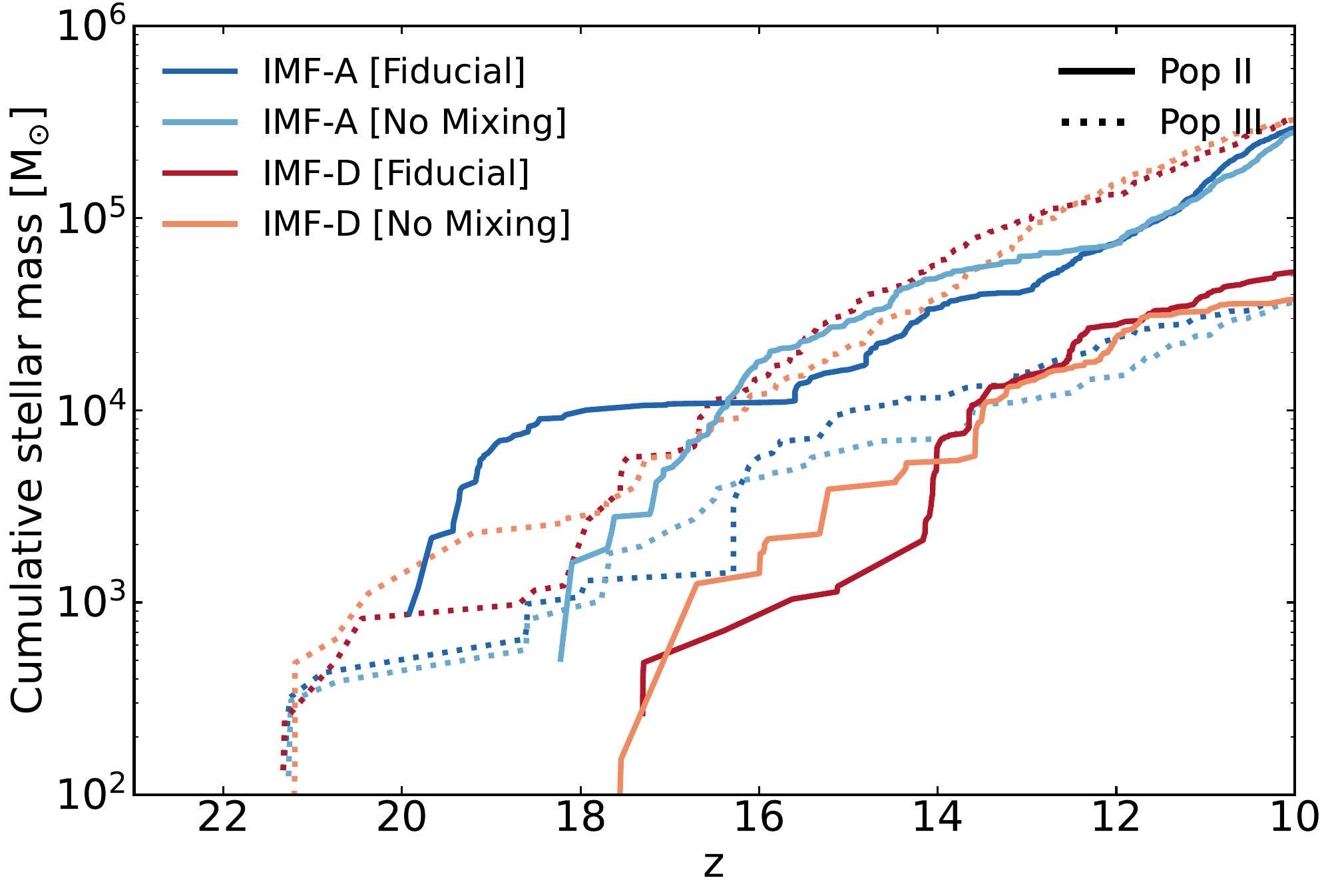}
\caption{\textbf{Results are robust to the variation of turbulent metal mixing model.} Cumulative stellar mass as a function of redshift. Removing turbulent mixing preserves the systematic difference between IMF-A and IMF-D.}
\label{fig:ext_mixing}
\end{figure}

\end{document}